\documentclass[sigconf,screen,nonacm]{acmart}
\usepackage{kotex}
\usepackage{booktabs}
\usepackage{placeins}
\usepackage{balance}

\setcopyright{none}
\newsavebox{\cardbox}

\title{User Satisfaction Prediction in the Era of AI-Generated Summaries at NAVER}

\author{Jina Lee}
\email{jinalee1697@ruri.waseda.jp}
\affiliation{%
  \institution{Waseda University}
  \city{Tokyo}
  \country{Japan}
}

\author{Young-In Song}
\email{song.youngin@navercorp.com}
\affiliation{%
  \institution{Naver Corporation}
  \city{Seongnam}
  \country{Korea}
}

\author{Jung Ah Park}
\email{jungaa.park@navercorp.com}
\affiliation{%
  \institution{Naver Corporation}
  \city{Seongnam}
  \country{Korea}
}

\author{Hee-Cheol Seo}
\email{heecheol.seo@navercorp.com}
\affiliation{%
  \institution{Naver Corporation}
  \city{Seongnam}
  \country{Korea}
}

\author{Tetsuya Sakai}
\email{tetsuyasakai@acm.org}
\affiliation{%
  \institution{Waseda University}
  \institution{Naver Corporation}
  \city{Tokyo}
  \country{Japan}
}

\begin{document}
\begin{abstract}

AI-generated summaries placed above the organic results, such as NAVER's
AI Briefing (AIB), let searchers find an answer without clicking. As a result, a
satisfied searcher and one who gave up can leave the same trace in the log,
and click-based measures of satisfaction become unreliable. We study
session-level satisfaction on NAVER through a user study in which
participants recorded 1,523 search sessions with a Whale browser extension that logs various user behaviours with satisfaction labels on a 5-point scale. An LLM judge given only a behavioural record of each search session, without any explicit user input, agrees with participants' gold labels at a Quadratic Weighted Kappa (QWK) of 0.484, with similar agreement across three different task types. Moreover, satisfaction is closely associated with how far the searcher scrolls and whether they use the AIB: sessions that reach deeper into the Search Engine Results Page (SERP) are rated lower, while sessions in which the searcher used the AIB are rated higher. We present an LLM-based framework that predicts user satisfaction on a real-world search platform using only the behaviour and content recorded in search logs. Predicting satisfaction at scale can reveal where searchers struggle, helping the platform identify their pain points. 

\end{abstract}



 
\maketitle

\section{Introduction}
NAVER, South Korea's leading web search portal, offers a unique search
ecosystem built on its own services. Its SERP brings together content from NAVER's products, such as Clips (short videos), shopping and news, alongside a ranked list of web results that combines blog, cafe and Knowledge-iN posts with other web documents. Since March 2025, an AI-generated summary called AI Briefing (AIB) has sat at the top of this page~\cite{naver2025aibriefing}.

Searchers can now get an answer
without clicking anything, so a user who reads the summary and leaves
satisfied produces the same trace as one who gives up. ``Good
abandonment'' was recognized before AI
summaries~\cite{li2009good, ye2022don}, but it is now far more
common: when an AI summary appears, users click fewer results and more
often end the session on the results
page~\cite{click, yang2025search+, ye2022don}.

With the change in SERP structure, how do we know when and where users are satisfied? Explicit feedback is rarely available in real-world search, so satisfaction must be inferred from behaviour logs~\cite{fox2005evaluating}. Moreover, prior studies have introduced document-level usefulness prediction, but what matters to the platform is the whole session, from the first query through every SERP. Usefulness concerns whether the information need was met, while satisfaction also reflects the comfort or effort involved in reaching that point ~\cite{ye2022don}. A search session can yield highly useful information yet result in low satisfaction~\cite{al2010review}.

We present an LLM-based framework that predicts session-level satisfaction from behaviour logs alone. We validate it against the ratings 109 participants gave to 1,523 of their own sessions, and then apply it unchanged to 21,258 sessions from NAVER's production logs. The LLM judge does not only label a session, it explains it. For each
session, it states the need it inferred and describes where the session struggled or succeeded, such as an AIB providing an answer to the query on the first try. Search platforms can therefore trace a low satisfaction label to a specific point in the session rather than relying on an aggregate metric.

{\let\thefootnote\relax\footnotetext{This experiment was conducted by the first author during her internship at NAVER.}}

\section{Related Work}
Our work focuses on two distinctions: how satisfaction is measured in SERPs with AI-generated summaries, and whether LLMs can provide reasoning based on behaviour logs and be applied to production logs. Recent work has found that AI-generated summaries have changed users' search behaviour. Eye-tracking work reports that the familiar F-shaped scanning pattern persists while visual attention shifts upward~\cite{allawati2026eye}, and behavioural studies find fewer clicks on organic links, more sessions resolved without any click, and more time spent on the SERP without clicking any web results~\cite{click, yang2025search+, ye2022don}.

%There is also evidence of fewer query reformulations, meaning shorter search sessions~\cite{}. 

TRUE prompts an LLM with a task-aware rubric to produce document-level usefulness labels, usefulness being a document's contribution toward the searcher's underlying task goal~\cite{dewan2026llm}. CLUE produces multi-level usefulness labels by placing search context and user behaviour in the prompt, structured after ordinal regression as a cascade of sequential binary classifiers, guided by think-aloud user guidelines~\cite{wang2025clue}. Both predict usefulness at the document level, and take explicit user feedback---session satisfaction ratings---among their prompt inputs. Such ratings exist in a laboratory study and not in production logs, so neither method can be applied where the measurement is most needed.

Related works have placed significance on the usefulness of documents, and we believe that the user's experience is more than at the document level. Real users interact at a wider scope, moving between documents, sometimes gaining the knowledge they want from the SERP and exiting ~\cite{kiseleva2016understanding, song2014context}. On a similar note,
concurrent work predicts satisfaction with AI overviews from user behaviour, but focuses on the overview shown for a single query~\cite{wang2026}. Unlike these methods, our framework judges whole sessions on SERPs with AI-generated summaries, and uses no explicit feedback as input or for training.

\section{Experimental Setup}

\subsection{User Study Design}

\begin{figure}[H]
    \centering
    \includegraphics[width=0.48\columnwidth]{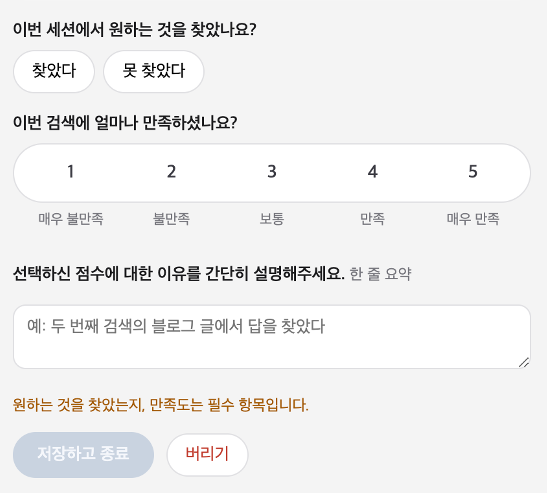}\hfill
    \includegraphics[width=0.51\columnwidth]{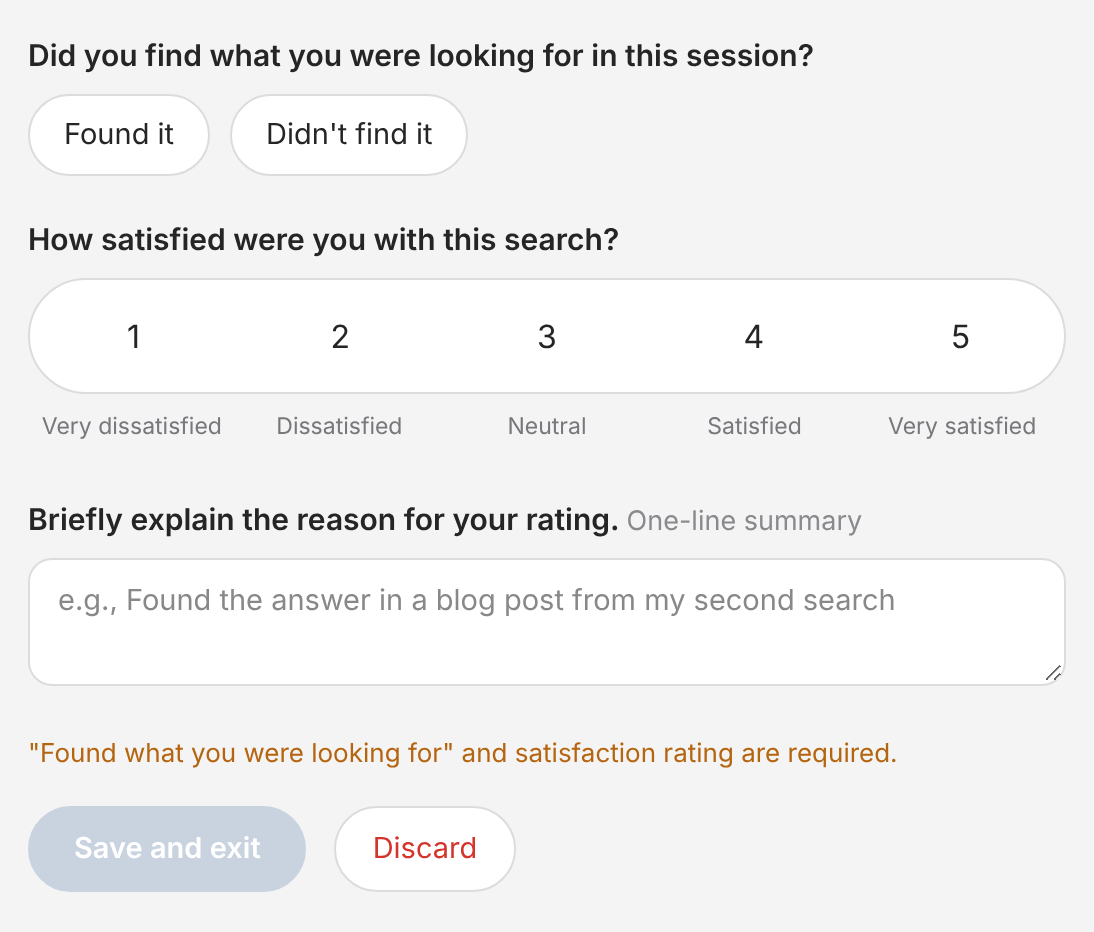}\hfill
    \caption{End-of-session questionnaire in the Whale extension (left: Korean original, right: English translation)}
    \label{fig:whale-ui}
\end{figure}

The user study was conducted with 109 employees from NAVER's engineering and research teams over roughly 10 days. To capture the range of search session types observed in production logs, we structured the study into three tasks. Task 1 targeted sessions with high AIB exposure: participants were given seven query terms associated
with frequent AIB triggering (meaning, comparison, recommendation, method, recipe, how to, and storage method) and asked to issue queries containing one of these terms or a close variant. For Task 2, each participant received 10 queries selected from NAVER search logs with sessions that exhibited multiple reformulations, which we treated as a behavioural proxy for difficulty.
Task 3 was a free-search task in which participants searched on topics of their own choosing. 

Each participant was asked to record a minimum of 4 search
sessions---Task 1 twice, and Tasks 2 and 3 once each---and up to 20 search sessions in total. Each participant was provided with a guideline that included the list of tasks and their descriptions, the definitions of the satisfaction labels, and instructions for using the extension interface.

\subsubsection{The Whale Extension}
To record user behaviour logs, a browser extension was developed and distributed to be run in Whale, a Chromium browser native to NAVER. Participants were asked to use Whale exclusively for the study.

At the start of every session, participants entered their name and the task number, and started the session. Participants then searched on NAVER as they normally would. Once participants completed the search session, they answered a short questionnaire in the extension---whether they found the information they were looking for, a satisfaction label on a 5-point scale and a reason. Figure~\ref{fig:whale-ui} shows the interface presented to the participants. Participants were allowed to discard any session where they experienced an issue with the extension or made a recording mistake, such as accidentally recording a second task within the same session. Therefore, all recorded sessions were approved by the participants themselves.

The NAVER SERP presents a number of sections, many of them specific to NAVER's ecosystem. We refer to these as ``blocks''. Prominent blocks include integrated web results (Blogs, Cafes, Knowledge-iN), AIB, advertisements, shopping and short videos (Clips).

During a search session, the extension recorded a range of behaviours: page loads, clicks, scroll positions, mouse hovers (pointer rests of at least 100\,ms), and text selection (drag-selected text). It also recorded every block on each result page---its rank, area name, and number of documents inside---and which block each click or hover fell within, along with the titles, snippets and posted dates of the results and the full text of the AIB. In addition, it stored the HTML and a screenshot of every new page, including the SERP and clicked documents.

From these signals, we assign each block one of four states:
\begin{description}
  \item[\textsc{never\_on\_screen}] No part of the block was within the viewport because the searcher never scrolled to it.
  \item[\textsc{passed}] On screen for less than 1000\,ms.
  \item[\textsc{considered}] On screen for 1000\,ms or more, and not
    clicked or interacted with.
  \item[\textsc{used}] The user clicked or interacted with the block.
\end{description}

\subsection{Data}
In total, 1,523 search sessions were collected from the user study. The extension stores events in the browser and uploads them to a collection database. The resulting data comprises a behaviour-log JSON file, the HTML files of the visited pages, and JPEG screenshots.

\subsubsection{Ground Truth}
The 5-point satisfaction labels collected from the participants serve as the ground truth. Participants rated each session with one of the following: 1 (very dissatisfied), 2 (dissatisfied), 3 (neutral), 4 (satisfied) and 5 (very satisfied). Each level is defined by how comfortable or frustrating the search felt overall, rather than whether the information need was met.

\subsubsection{Session Cards}
Once the logs are collected, a processing script generates one card per user session, a condensed JSON file with one step per query. Each step records the query and the deepest scroll depth reached, every result block with its type, rank, state and time on screen, and the text of the
AIB. It also includes the titles, snippets and dates of the results in the blocks the user looked at or used, as well as the opened documents with their text, date and the time each was on screen.

Information such as raw timestamps and raw document content is pre-processed by code, so that the LLM judges the card rather than having to measure it. Figure~\ref{fig:card-example} (a) shows a sample card from a single-query session. The card omits any information that may give away the ground truth, such as whether the information need was resolved or the reason for the satisfaction label. 

\subsection{LLM Judge}

\begin{figure}[H]
\small\raggedright
\noindent\textbf{(a) Session card}\par
\vspace{3pt}
\begin{lrbox}{\cardbox}%
\begin{minipage}{\dimexpr\columnwidth-2\fboxsep\relax}
\raggedright\fontsize{7}{10}\selectfont\ttfamily
\begin{verbatim}
q1 "Incheon Airport WiFi Dosirak"
   typed, deepest scroll 44%
 rank  block              state      on screen
 1     Ads                CONSIDERED     16.0s
 2     Web                USED           19.9s
 3     Place (map)        CONSIDERED     20.8s
 4     Influencer posts   CONSIDERED      6.1s
 5     Related searches   CONSIDERED      5.3s
 6     Popular blog posts CONSIDERED      5.2s
 7     Web                NEVER_ON_SCREEN
 opened: "WiFi Dosirak pickup and return locations"
         wifidosirak.com, on screen 30.7s
\end{verbatim}
\end{minipage}%
\end{lrbox}%
\noindent\colorbox{gray!8}{\usebox{\cardbox}}
\vspace{6pt}

\noindent\textbf{(b) Participant's rationale}\par
\vspace{3pt}
\begin{lrbox}{\cardbox}%
\begin{minipage}{\dimexpr\columnwidth-2\fboxsep\relax}
\raggedright\fontsize{8}{10}\selectfont\ttfamily
satisfaction\_label: 5\\
need\_resolved: true\\[4pt]
rationale: "I could find the website for WiFi Dosirak pickup and
return locations near the top."
\end{minipage}%
\end{lrbox}%
\noindent\colorbox{gray!8}{\usebox{\cardbox}}
\vspace{6pt}

\noindent\textbf{(c) LLM judge's reasoning}\par
\vspace{3pt}
\begin{lrbox}{\cardbox}%
\begin{minipage}{\dimexpr\columnwidth-2\fboxsep\relax}
\raggedright\fontsize{8}{10}\selectfont\ttfamily
satisfaction\_label: 5\\
need\_resolved: true\\[4pt]
Reasoning: "...The ideal happened almost exactly: one typed query, the
operator's own pickup/return page at rank 2, one document opened that
carried the payoff (locations, hours, unmanned self-pickup), 44\%
scroll, and a current operator source. The single excess over the
ideal is the 16.0s ad block at rank 1 with no docs, but it sat on the
payoff's own screen, cost no travel, no extra query and no extra
document."
\end{minipage}%
\end{lrbox}%
\noindent\colorbox{gray!8}{\usebox{\cardbox}}
\caption{Task 2 sample search session. (a) and (c) are truncated.}
\label{fig:card-example}
\end{figure}

For the LLM judge, GLM-5.3-Flash is used without fine-tuning, at temperature~0, through a batch API. Each card is supplied together with a prompt and instructions describing how to judge the session on the basis of the behaviour and
the content the user interacted with. The prompt was tested in a preliminary stage of the user study, which involved only 6 participants and 30 search sessions. Because temperature~0 does not guarantee determinism, we feed each card to the LLM twice, average the two labels, and round half down---similar to assigning two or more human assessors in IR tasks~\cite{abolghasemi2024cause, jiang2015understanding}.

\subsection{Evaluation Metrics}
We report Quadratic Weighted Kappa (QWK), accuracy, macro- and weighted-F1, and mean absolute error (MAE). Since satisfaction labels are on an ordinal scale, we focus on QWK, an ordinal agreement measure that penalizes disagreements by the square of their distance. QWK also corrects for chance agreement and for the distribution of labels, avoiding inflated agreement scores~\cite{cohen1968weighted}.

\section{Results}

\subsection{Agreement with participants' labels}

\begin{figure}[H]
    \includegraphics[width=0.6\columnwidth]{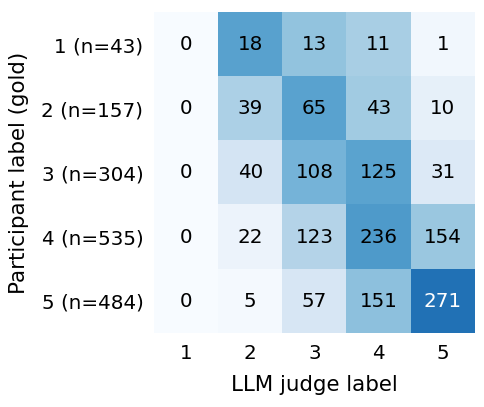}
    \caption{Confusion matrix between participant label and LLM judge's label}
    \label{fig:agreement}
\end{figure}

\begin{table}[H]
\caption{Agreement between the LLM judge and participants' satisfaction labels on a 5-point scale, by task type.}
\label{tab:task}
\small\setlength{\tabcolsep}{4pt}
\begin{tabular}{@{}lrrrrrr@{}}
\toprule
Task & $n$ & Accuracy & QWK & Macro-F1 & Weighted-F1 & MAE \\
\midrule
1 & 710 & 0.459 & 0.475 & 0.330 & 0.451 & 0.683 \\
2 & 465 & 0.413 & 0.501 & 0.309 & 0.410 & 0.729 \\
3 & 348 & 0.391 & 0.463 & 0.306 & 0.387 & 0.764 \\
\midrule
Overall & 1,523 & 0.429 & \textbf{0.484} & 0.320 & 0.425 & 0.716 \\
\bottomrule
\end{tabular}
\end{table}
Table~\ref{tab:task} compares the LLM judge's labels with each participant's label. Across all sessions, the LLM judge reaches a QWK of 0.484, which corresponds
to moderate agreement~\cite{landis1977measurement}, with an accuracy of 0.429, a weighted F1 of 0.425, and an MAE of 0.716. Most disagreements are small since 87.3\% of the LLM judge's labels fall within one point of the participant's. Figure~\ref{fig:agreement} shows the full confusion matrix. Low satisfaction labels are rare in the data, as a satisfaction label of 1 represents 2.8\% of all data. The judge is most reliable at the top of the scale, where 87\% of the sessions participants rated 5 are judged 4 or 5.

It should also be noted that the queries collected in the user study were more complex than typical searches. For example, one session consisted of three queries in
sequence, ``fire insurance insurer comparison'', ``fire insurance insurer direct comparison'' and ``fire insurance Samsung Fire DB comparison''. The participant was looking for a comparison across insurance companies, which is rarely provided in a single document, and rated the session 2 with the need unresolved. The LLM judge assigned the same label with reasoning that matched the participant's rationale. 

Figure~\ref{fig:card-example} shows a high-rated single-query session for comparison. The participant found the desired information near the top of the results and rated the session 5. The LLM judge assigned the same label, agreed that the need was resolved, and gave the same reason.
Together with the previous example, this illustrates that the LLM judge can identify both high and low satisfaction with the correct rationale. 

\begin{table}[t]
  \caption{Satisfaction and behaviour in single-query sessions, by (a) scroll depth and by (b) AIB use.}
  \label{tab:main-groups}
  \small
  \begin{tabular}{lrrrrr}
    \toprule
    & $n$ & Label & Resolved & Scroll & Doc. opened \\
    \midrule
    \multicolumn{6}{l}{\textbf{(a) Scroll Depth}} \\
    $\le$25\% (top) & 433 & 4.37 & 96\% & 10\% & 0.71 \\
    26--50\% & 252 & 4.03 & 94\% & 39\% & 1.77 \\
    51--75\% & 182 & 3.77 & 91\% & 63\% & 2.37 \\
    $>$75\% (bottom) & 234 & 3.30 & 78\% & 88\% & 2.68 \\
    \midrule
    \multicolumn{6}{l}{\textbf{(b) AIB}} \\
    Used & 606 & 4.18 & 96\% & 38\% & 1.40 \\
    Not shown & 361 & 3.60 & 83\% & 53\% & 2.32 \\
    \bottomrule
  \end{tabular}
\end{table}

\subsection{Scroll depth}

Table~\ref{tab:main-groups} (a) groups single-query sessions by how far down the results page the searcher scrolled. Satisfaction decreases as participants travel further down the SERP. Search sessions that stayed within the top quarter of the page received an average label of 4.37 ($n=433$), while those that reached the bottom quarter received 3.30 ($n=234$), a difference of 1.07 points (95\% CI [0.82, 1.32]). The decline is steady across all four depths, and the share of sessions marked resolved falls with it, from 96\% to 78\%. Satisfied searchers tend to find their answer on the results page
itself, while less satisfied searchers move on to open more documents: across all sessions, participants' mean label falls from 4.01 for sessions with no document opened to 3.64 for sessions with three or more. In contrast to click-based measures, which treat a click as a
sign of success~\cite{ye2022don, 2005}, more clicks here go with lower satisfaction.

\subsection{AI Briefing}
Table~\ref{tab:main-groups} (b) shows the relationship between AIB use and satisfaction labels. Sessions where the participant used the AIB were rated higher than sessions without a briefing, at 4.18 ($n=606$) versus 3.60 ($n=361$), a difference of 0.58 points (95\% CI [0.42, 0.73]). Part of this difference may reflect the effort saved by the AIB. Sessions with a used AIB scrolled less (38\% vs.\ 53\% deepest scroll) and opened fewer documents (1.40 vs.\ 2.32). This contrasts with previous experiments on Google, where presence of AI Overviews had no statistically significant effect on searcher satisfaction~\cite{wang2026ai, agarwal2026impact}.

\subsection{Application to Production Logs}

\begin{table}[H]
\caption{Judged satisfaction on 21,258 NAVER production sessions by
query-frequency tier.}
\label{tab:production}
\small
\setlength{\tabcolsep}{4pt}
\begin{tabular}{lrrrrrrr}
\toprule
Tier & $n$ & Mean & Resolved & 2 & 3 & 4 & 5 \\
\midrule
Head      & 1,990  & 4.05 & 96.8\% &  7.3\% & 21.3\% & 41.0\% & 30.4\% \\
Torso     & 7,277  & 3.96 & 96.0\% &  8.1\% & 25.2\% & 41.1\% & 25.6\% \\
Tail      & 5,446  & 3.85 & 93.8\% & 10.4\% & 27.4\% & 40.9\% & 21.3\% \\
Hard tail & 6,545  & 3.59 & 87.7\% & 16.5\% & 34.0\% & 35.8\% & 13.6\% \\
\midrule
All       & 21,258 & 3.83 & 93.0\% & 11.2\% & 28.1\% & 39.4\% & 21.2\% \\
\bottomrule
\end{tabular}
\end{table}

All the information in the session cards, originally designed for the
user study, could be recovered from NAVER's search logs, and the LLM judge ran on production sessions without any modification to the prompt
or the structure of the card. The framework therefore does not depend
on the study extension: any log source from which the card can be
assembled is sufficient, which makes it both scalable and flexible.

We applied the tested framework to 21,258 sessions sampled from NAVER
search logs. Production logs carry no satisfaction label, so the judge’s accuracy cannot be measured on them. Instead, we report the distribution of judged labels and compare it across NAVER's query-frequency tiers, from head (frequent) to hard tail (extremely rare), in Table~\ref{tab:production}. Similar to our user study, the production sample leans heavily toward rare queries. Only 9\% of sessions came from head queries, while more than half came from the tail, including 31\% from the hard tail. 

The mean judged label is 3.83, and 93.0\% of sessions are judged resolved.
Judged satisfaction falls steadily with query frequency, from 4.05 for head queries to 3.59 for hard-tail queries. Rarer queries are harder to serve~\cite{downey2007heads}, and the LLM judge recognizes this pattern without any labels. 

\section{Conclusion}
We presented an LLM-based framework that labels search session satisfaction from behaviour logs alone, without explicit feedback. In a user study of 109 participants, the LLM judge's satisfaction labels reached moderate agreement with participants' own ratings, and its explanations often matched the participants' rationales. The same session cards could be assembled directly from NAVER's production logs and judged at scale with no change to the prompt or the card structure, where judged satisfaction fell
steadily as queries became rarer. The user study also showed that AIB use and scroll depth were closely associated with satisfaction, and that searchers who opened more documents were less satisfied, a pattern that click-based measures cannot capture. Search platforms can therefore use the framework to estimate overall satisfaction and understand both where users struggle and what keeps them satisfied.

\section*{Presenter Biography}
Jina Lee is a Master’s student in Computer Science and Communications Engineering at Waseda University, where she researches under the guidance of Professor Tetsuya Sakai. Her research is in information retrieval evaluation, with a focus on LLM-based assessment of relevance and user satisfaction. The user study reported here was conducted during her internship at NAVER Corporation in Seongnam, Korea, where she worked on research in AI search solutions under the guidance of Dr. Young-In Song, Dr. Jung-Ah Park and Dr. Hee-Cheol Seo. 
 
\section*{About NAVER Corporation}
NAVER Corporation, founded in 1999 and headquartered in Seongnam, South
Korea, operates the country's leading web search portal. Beyond search,
its services span commerce, fintech, cloud and content, and it conducts
research in AI search solutions. 

\section*{Acknowledgements}
This work was supported by NAVER Corporation and Waseda University's Global Research Center (GRC)  Support Program (Project No. GRC-kojin-2504).

\clearpage

\section*{GenAI Usage Disclosure}
Generative AI was used to improve the clarity and readability of the article. All data analysis and core contributions were conducted by the authors.

\balance
\bibliographystyle{ACM-Reference-Format}
\bibliography{software}

\end{document}